\documentclass[conference]{IEEEtran}
\IEEEoverridecommandlockouts
\usepackage[
    style=ieee,
    maxnames=3,
    maxbibnames=3
]{biblatex}
\usepackage{amsmath,amssymb,amsfonts}
\usepackage{mathtools}
\usepackage{algorithm}
\usepackage{algpseudocode}
\usepackage{graphicx}
\usepackage{textcomp}
\usepackage[left=0.625in, right=0.625in, top=0.75in, bottom=1.0in]{geometry}
\usepackage{xcolor}
\usepackage{adjustbox}
\usepackage{pgfplots, tikz}
\usetikzlibrary{positioning, arrows, decorations.pathreplacing,
                 decorations.pathmorphing, calc, shapes.geometric, fit}
\usepgfplotslibrary{groupplots}
\usepackage{enumitem}
\usepackage{caption, subcaption}
\pgfplotsset{compat=1.18}
\DeclareUnicodeCharacter{0308}{ }
\usepackage[T1]{fontenc}
\usepackage{amsthm, bm, siunitx}
\DeclareSIUnit{\belmilliwatt}{Bm}
\DeclareSIUnit{\dBm}{\deci\belmilliwatt}
\newtheorem{theorem}{Theorem}
\newtheorem{proposition}[theorem]{Proposition}
\newtheorem{remark}{Remark}

\DeclareMathOperator*{\expc}{\mathbb{E}}
\newcommand{\expec}[1]{\expc\left[#1\right]}

\DeclareMathOperator*{\trace}{tr}
\newcommand{\tr}[1]{\trace\left(#1\right)}

\newcommand{\gauss}[1]{\mathcal{N}\left(\bm{0}, #1\right)}

\newcommand{\eye}{\bm{\mathrm{I}}}

\newcommand{\herm}{^{\mathrm{H}}}
\newcommand{\tran}{^{\mathrm{T}}}

\newcommand{\C}{\mathbb{C}}
\newcommand{\R}{\mathbb{R}}

\newcommand{\psdcone}[1]{\mathbb{S}^{#1}_{+}}
\newcommand{\pdcone}[1]{\mathbb{S}^{#1}_{++}}

\newcommand{\xbar}{\overline{\bm{x}}}

\newcommand{\ubar}{\overline{\bm{u}}}
\newcommand{\xdel}{\delta\bm{x}}

\newcommand{\udel}{\delta\bm{u}}
\newcommand{\fx}{\bm{F}_{\x_n}}
\newcommand{\fu}{\bm{F}_{\bu_n}}

\newcommand{\cx}{\bm{c}_{\x_n}}
\newcommand{\cu}{\bm{c}_{\bu_n}}
\newcommand{\cxx}{\bm{C}_{\x\x_{n}}}
\newcommand{\cuu}{\bm{C}_{\bu\bu_{n}}}
\newcommand{\cxu}{\bm{C}_{\x\bu_{n}}}
\newcommand{\cux}{\bm{C}_{\bu\x_{n}}}

\newcommand{\sx}{\bm{s}^{\x}}

\newcommand{\sxx}{\bm{S}^{\x}}

\newcommand{\lff}{\bm{l}_n}
\newcommand{\lfb}{\bm{L}_n}

\newcommand{\x}{\bm{x}}
\newcommand{\y}{\bm{y}}
\newcommand{\ch}{\bm{H}}

\newcommand{\z}{\bm{z}}

\newcommand{\bu}{\bm{u}}

\newcommand{\nt}{N_{T}}

\usepackage[capitalise,noabbrev]{cleveref}
\crefname{equation}{Eq.}{Eqs.}
\Crefname{equation}{Eq.}{Eqs.}

\def\BibTeX{{\rm B\kern-.05em{\sc i\kern-.025em b}\kern-.08em
    T\kern-.1667em\lower.7ex\hbox{E}\kern-.125emX}}

\AtEveryBibitem{\clearfield{doi}\clearfield{url}\clearfield{isbn}\clearfield{issn}%
  \clearfield{urlyear}\clearfield{urlmonth}\clearfield{urlday}%
  \clearfield{note}\clearlist{language}\clearfield{abstract}%
  \clearfield{number}\clearlist{publisher}\clearlist{location}}

\begin{document}

\title{Position Is Power: Joint Motion Control and Transmit Policy Optimization in Multi-Agent MIMO-BC Networks
\thanks{
This work was supported by the German Federal Ministry of Research, Technology
and Space (BMFTR) under Grants 16KISS013 (CommUnity), 16KIS2414 (6G-life,
``Souver{\"a}n. Digital. Vernetzt.'') and 16KIS2462 (AISAC), and by the German
Research Foundation (DFG) under Project ID 565653523 (Priority Programme
SPP~2378 ``Resilient Worlds'') and Project ID 390696704 (Germany's Excellence
Strategy, EXC~2050/2, Cluster of Excellence ``Centre for Tactile Internet with
Human-in-the-Loop'' (CeTI), TUD Dresden University of Technology).
}
}

\author{
\IEEEauthorblockN{
Vlad~C.~Andrei,
Xinyang~Li,
Aladin~Djuhera,
Amin~Seffo,
Ullrich~J.~M{\"o}nich,
Holger~Boche}
\IEEEauthorblockA{Technical University of Munich, Munich, Germany\\
Email: \{vlad.andrei,
xinyang.li,
aladin.djuhera,
amin.seffo,
moenich,
boche\}@tum.de
}}

\maketitle
\begin{abstract}
This work addresses the joint optimization of transmit policy and motion
control in MIMO broadcast networks with mobile agents. We formulate a
finite-horizon optimal control problem encoding trajectory tracking,
collision avoidance, and queue stability, and propose an alternating
algorithm that decouples it into an information subproblem and a motion
subproblem. For the information subproblem, we prove that a
stability-optimal transmit policy always exists for any agent trajectory
inducing stationary and ergodic channels, and is obtainable via convex
optimization in the dual multiple-access channel~(MAC). We further prove
that the stability region of the MIMO broadcast channel equals the
ergodic capacity region of the dual MAC. For the motion subproblem, we
establish a potential differential game structure that guarantees a pure
Nash equilibrium computable via the potential iterative Linear Quadratic
Regulator~(iLQR). The pure equilibrium yields deterministic trajectories
and hence ergodic channels, ensuring queue stability at every iteration
of the alternating procedure. Numerical results validate all theoretical
findings. To the best of our knowledge, this is the first framework to
jointly optimize capacity-achieving transmit policies and multi-agent
motion controls, and it characterizes the fundamental limits of the
communication and control co-design that 6G networks target for
connected autonomous systems.
\end{abstract}

\begin{IEEEkeywords}
Optimal Control, Wireless Communications, Resource Allocation, MU-MIMO, Navigation
\end{IEEEkeywords}

\section{Introduction}
\label{sec:intro}

In applications ranging from autonomous warehousing to search and rescue,
teams of autonomous ground vehicles~(AGVs) must simultaneously navigate to assigned
destinations, avoid collisions, and maintain reliable data links to a
central base station~(BS). These objectives are tightly coupled: the
physical trajectory each AGV follows directly shapes the wireless
channel it experiences, which in turn governs the rate at which data can
be delivered and queues can be drained~\cite{saad2019vision6g}.
This entanglement sits at the heart of sixth-generation~(6G) wireless
networks, which are architected to natively support connected autonomous
systems and networked robotics
\cite{saad2019vision6g, seguel2026joint}.

The importance of jointly optimizing communication resources and control
performance was recognized early in the networked control literature
\cite{xiao2003joint} and has since been extended to wireless channels
and multi-agent settings \cite{georgiadis2006resource}.
The communications community established the fundamental limits of
multi-user MIMO broadcast channels, namely capacity-achieving transmit
policies via dirty-paper coding~(DPC) \cite{caire2003sum}, BC-MAC
duality \cite{vishwanath_duality_2003}, and stability-optimal scheduling
under queueing constraints
\cite{boche_optimal_2004}. On the control side,
potential differential games
\cite{fonseca-morales_potential_2018, kavuncu_potential_2021} provide a
tractable framework for multi-agent trajectory planning. In our prior
work \cite{andrei2025joint}, we formulated the joint communication and
control problem for a single agent in point-to-point MIMO-OFDM channels.

Despite these advances, the joint design of transmit policies and motion
controls in multi-agent MIMO broadcast networks remains largely
unexplored. Networked control works rely on simplified channel models
\cite{xiao2003joint}, MIMO-BC scheduling assumes static users
\cite{boche_optimal_2004}, and potential game planning
treats the channel as fixed \cite{kavuncu_potential_2021}.
To close this gap, we extend our work in~\cite{andrei2025joint} and
propose a framework that jointly optimizes capacity-achieving transmit
policies and nonlinear multi-agent motion controls under stochastic
queueing and collision avoidance constraints, with our contributions
being as follows:

\textit{(i)} We formulate the joint optimization of transmit policy and
motion controls as a finite-horizon optimal control problem 
and propose a scalable alternating algorithm
that decouples it into a convex information subproblem solved via
BC-MAC duality, and a motion subproblem solved via potential iLQR.

\textit{(ii)} We show that the stability region of the MIMO-BC equals
the ergodic capacity region of the dual MAC, and that the motion
subproblem is a potential differential game whose pure Nash equilibrium
guarantees ergodic channels and hence queue stability.

\textit{(iii)} We show that queue stability holds at every iteration of
the alternating procedure, not only at
convergence, and validate this numerically. Surprisingly, 
no communication-motion tradeoff arises, unlike in \cite{andrei2025joint}, 
because the queue-based
objective saturates once backlogs are drained
and depends only on the arrival rates.

\section{System Model}
\label{sec:sys_model}
We consider a base station~(BS) with $\nt$ antennas and $K$
AGVs, each with $r_k$ receive antennas (Fig.~\ref{fig:system_model}).
AGV $k$ has motion state $\x^{(m)}_{k,n} \in \R^{N_{x_k}}$ evolving as
$\x^{(m)}_{k,n+1} = \bm{f}_{k}^{(m)}(\x^{(m)}_{k,n}, \bu^{(m)}_{k,n})$,
where $\bu^{(m)}_{k,n} \in \R^{N_{u_k}}$ is the control input and
$\bm{f}_k^{(m)}$ is twice differentiable. The BS transmits via a MIMO
broadcast channel using dirty-paper coding~(DPC)
\cite{weingarten_capacity_2006}:
\begin{align}
    \bm{s}_n &= \textstyle\sum_{k=1}^{K} \bm{s}_{k,n},
    \;\; \bm{s}_{k,n} \sim \gauss{\bm{S}_{k,n}} \in \C^{\nt},
    \label{eq:tx_signal} \\
    \y_{k,n} &= \ch_{k,n} \bm{s}_n + \z_{k,n} \in \C^{r_k},
    \label{eq:rx_signal}
\end{align}
where $\ch_{k,n} = \ch_k(\x_{k,n}^{(m)}) \in \C^{r_k \times \nt}$
depends on the AGV's position and
$\z_{k,n} \sim \gauss{\sigma^2 \eye_{r_k}}$. Under DPC encoding order
$\pi_n \in \Pi_K$, where $\Pi_K$ denotes the set of all permutations of
$\{1, \dots, K\}$, the achievable rate for user $\pi_n(k)$ is
\begin{align}
    &R_{k,n} = \log\det(\eye_{r_k} + \bm{Y}^{-1}_{\pi_n(k),n}
               \ch_{\pi_n(k),n} \bm{S}_{\pi_n(k), n}
               \ch\herm_{\pi_n(k),n}), \nonumber \\
    &\bm{Y}_{\pi_n(k),n} = \sigma^2 \eye_{r_k} + \ch_{\pi_n(k),n}
               \textstyle\sum_{k'>k}\bm{S}_{\pi_n(k'), n}
               \ch\herm_{\pi_n(k),n}.
    \label{eq:rate}
\end{align}
Each AGV maintains a bit queue $q_{k,n}$ with dynamics
\begin{equation}
    q_{k,n+1} = \left(q_{k,n} - R_{k,n}\Delta T\right)^{+} + b_{k,n},
    \label{eq:queue}
\end{equation}
where $(\cdot)^{+} \triangleq \max(\cdot, 0)$,
$b_{k,n} \sim \mathrm{Poiss}(\lambda_k)$ and $\Delta T$ is the slot
duration. The transmit policy is
$\bu_{n}^{(w)} \triangleq (\pi_n, \bm{S}_n) \in \mathcal{U}^{(w)}$
with positive-semidefinite (PSD) $\bm{S}_{k,n} \in \psdcone{\nt}$.

The vector $\bm{\lambda}=[\lambda_1\,\dots\,\lambda_K]\in\R^K$ 
is called the arrival rate vector.
Stacking into
$\x_{k,n} \triangleq [(\x^{(m)}_{k,n})\tran, q_{k,n}]\tran$, the
global state $\x_n \triangleq \{\x_{k,n}\}_{k=1}^{K}$ obeys
\begin{equation}
    \x_{n+1} = \bm{f}\!\left(\x_n,\, \bu^{(m)}_n,\, \bu^{(w)}_n\right),
    \label{eq:state_space_full}
\end{equation}
where $\bu^{(m)}_n$ shapes the channels $\ch_{k,n}$ while $\bu^{(w)}_n$
acts only on the queues.

\tikzset{
    icon/.style={draw=black, line width=0.6pt, line join=round, line cap=round},
    bsmast/.pic={
        \draw[icon] (-0.32,0.00) -- (0.21,0.31) -- (-0.12,0.62) -- (0.02,0.94);
        \draw[icon] ( 0.32,0.00) -- (-0.21,0.31) -- ( 0.12,0.62) -- (-0.02,0.94);
        \draw[icon] (-0.21,0.31) -- (0.21,0.31);
        \draw[icon] (-0.12,0.62) -- (0.12,0.62);
        \draw[icon] (-0.43,0.00) -- (0.43,0.00);
        \fill (0,1.00) circle (0.07);
        \draw[icon] (0,1.00) circle (0.19);
        \draw[icon] (0,1.00) circle (0.31);
    },
    agv/.pic={
        \draw[icon, fill=orange!12] (-0.78,-0.20) rectangle (0.86,0.22);
        \draw[icon, fill=white] (-0.42,-0.20) circle (0.17);
        \draw[icon, fill=white] ( 0.50,-0.20) circle (0.17);
        \fill (-0.42,-0.20) circle (0.055);
        \fill ( 0.50,-0.20) circle (0.055);
        \draw[icon, fill=orange!12] (-0.62,0.22) rectangle (-0.38,0.80);
        \draw[icon, fill=orange!12] (-0.24,0.26) rectangle (0.86,0.48);
        \draw[icon, fill=orange!12] (-0.24,0.54) rectangle (0.86,0.76);
        \draw[icon] (-0.62,0.64) -- (-0.80,0.64);
        \foreach \r in {0.11,0.20,0.29} {
            \draw[icon] ([shift={(-0.80,0.64)}]125:\r) arc (125:235:\r);
        }
    }
}

\newcommand{\legsample}[1]{%
    \tikz[baseline=-0.55ex]{%
        \useasboundingbox (0,-0.05) rectangle (0.7,0.05);
        \draw[#1] (0,0) -- (0.7,0);}}

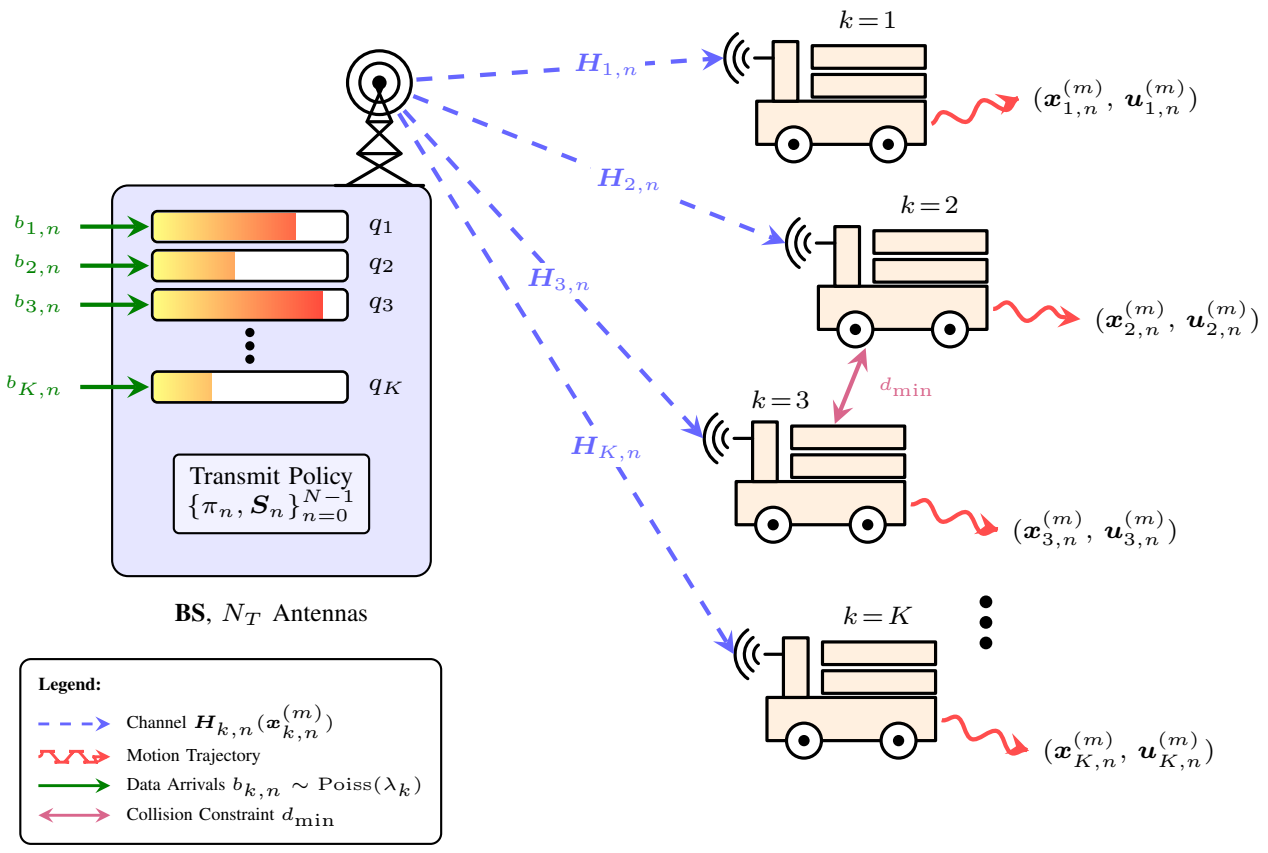
\begin{figure}[t]
\centering
\begin{tikzpicture}[
    >=stealth,
    font=\footnotesize,
    bs/.style={draw, fill=blue!10, rounded corners=3pt, align=center},
    qframe/.style={draw, line width=0.5pt, rounded corners=1pt},
    channel/.style={->, dashed, thick, blue!60},
    motion/.style={->, thick, red!70, decorate,
                   decoration={snake, amplitude=1.5pt, segment length=8pt}},
    label_box/.style={draw=none, fill=white, inner sep=1.5pt, font=\scriptsize},
    scale=0.68, transform shape
]

\node[bs, minimum width=3.1cm, minimum height=3.8cm] (bs) at (0, 0) {};
\pic at (1.05, 1.90) {bsmast};
\node[font=\scriptsize] at (0, -2.27) {\textbf{BS}, $\nt$ Antennas};

\foreach \k/\yy/\lvl in {1/1.50/0.74, 2/1.12/0.42, 3/0.74/0.88, K/-0.06/0.30} {
    \fill[white] (-1.16,\yy-0.15) rectangle (0.74,\yy+0.15);
    \begin{scope}
        \clip (-1.14,\yy-0.13) rectangle ({-1.14+1.86*\lvl},\yy+0.13);
        \shade[left color=yellow!50, right color=red!80]
            (-1.14,\yy-0.13) rectangle (0.72,\yy+0.13);
    \end{scope}
    \draw[qframe] (-1.16,\yy-0.15) rectangle (0.74,\yy+0.15);
    \node[font=\scriptsize, right] at (0.82,\yy) {$q_{\k}$};
    \draw[->, thick, green!50!black] (-1.86,\yy) -- (-1.19,\yy);
    \node[font=\tiny, green!50!black, left] at (-1.90,\yy) {$b_{\k,n}$};
}
\foreach \dy in {-0.13, 0, 0.13} { \fill (-0.21, 0.34+\dy) circle (0.045); }

\node[draw, fill=blue!5, rounded corners=1pt, minimum width=1.9cm,
      font=\scriptsize, align=center] (dpc) at (0, -1.10)
      {Transmit Policy\\$\{\pi_n, \bm{S}_n\}_{n=0}^{N-1}$};

\pic at (5.50, 2.50) {agv};
\pic at (6.10, 0.70) {agv};
\pic at (5.30,-1.20) {agv};
\pic at (5.60,-3.30) {agv};

\node[font=\scriptsize] at (5.80, 3.52) {$k\!=\!1$};
\node[font=\scriptsize] at (6.40, 1.72) {$k\!=\!2$};
\node[font=\scriptsize] at (4.95,-0.18) {$k\!=\!3$};
\node[font=\scriptsize] at (5.90,-2.28) {$k\!=\!K$};

\foreach \dy in {-0.20, 0, 0.20} { \fill (6.95,-2.35+\dy) circle (0.062); }

\draw[channel] (1.41, 2.93) --
    node[label_box, pos=0.62] {$\ch_{1,n}$} (4.40, 3.14);
\draw[channel] (1.38, 2.77) --
    node[label_box, pos=0.58] {$\ch_{2,n}$} (5.00, 1.34);
\draw[channel] (1.29, 2.63) --
    node[label_box, pos=0.52] {$\ch_{3,n}$} (4.20,-0.56);
\draw[channel] (1.24, 2.60) --
    node[label_box, pos=0.62] {$\ch_{K,n}$} (4.50,-2.66);

\draw[motion] (6.42, 2.50) -- ++(0.85, 0.25)
    node[right, font=\scriptsize, text=black] {$(\x^{(m)}_{1,n},\, \bu^{(m)}_{1,n})$};
\draw[motion] (7.02, 0.70) -- ++(0.85,-0.10)
    node[right, font=\scriptsize, text=black] {$(\x^{(m)}_{2,n},\, \bu^{(m)}_{2,n})$};
\draw[motion] (6.22,-1.20) -- ++(0.85,-0.25)
    node[right, font=\scriptsize, text=black] {$(\x^{(m)}_{3,n},\, \bu^{(m)}_{3,n})$};
\draw[motion] (6.52,-3.30) -- ++(0.85,-0.30)
    node[right, font=\scriptsize, text=black] {$(\x^{(m)}_{K,n},\, \bu^{(m)}_{K,n})$};

\draw[<->, thick, purple!60] (5.78, 0.32) -- (5.48,-0.42);
\node[font=\tiny, purple!60] at (6.18,-0.06) {$d_{\min}$};

\node[draw, fill=white, rounded corners=2pt, align=left, font=\tiny,
      inner sep=5pt, anchor=north west] at (-2.45, -2.70) {
    \textbf{Legend:} \\[3pt]
    \legsample{channel}\;\; Channel $\ch_{k,n}(\x^{(m)}_{k,n})$ \\[2pt]
    \legsample{motion}\;\; Motion Trajectory \\[2pt]
    \legsample{->, thick, green!50!black}\;\; Data Arrivals $b_{k,n} \sim \mathrm{Poiss}(\lambda_k)$ \\[2pt]
    \legsample{<->, thick, purple!60}\;\; Collision Constraint $d_{\min}$
};

\end{tikzpicture}
\caption{A BS with $\nt$ antennas serves $K$ AGVs.}
\label{fig:system_model}
\end{figure}

\section{Problem Formulation}
As stated in Section~\ref{sec:sys_model}, each AGV must reach its
individual reference pose, they must avoid inter-agent collisions, and
all parties must collectively ensure that information queues remain
stable. These objectives are encoded in the following finite-horizon
optimal control problem:
\begin{align}
    &\min_{
    \substack{
        \{\bu^{(m)}_n\}_{n=0}^{N-1} \\
        \{\pi_n, \bm{S}_n \}_{n=0}^{N-1}
    }
    } \quad c_N(\x_N) + \sum_{n=0}^{N-1} c_n\!\left(\x_n,\, \bu^{(m)}_n\right)
    \label{eq:problem_full} \tag{P} \\
    &\mathrm{s.t.} \quad
     \x_{n+1} = \bm{f}\!\left(\x_n,\, \bu^{(m)}_n,\, \pi_n,\, \bm{S}_n\right),
    \label{eq:dyn_constraint} \\
    & \bm{S}_{k,n} \in \psdcone{\nt}, \;\;
      \sum_{k=1}^{K}\tr{\bm{S}_{k,n}} \leq P_{\max}, \;\;
      \pi_n \in \Pi_K,
    \label{eq:wireless_constraint}
\end{align}
for all $n = 0, \dots, N-1$ and $k = 1, \dots, K$. The stage cost
$c_n$ is given by the superposition of three terms:
\begin{align} 
    &c_n(\x_n, \bu^{(m)}_n) =
    c_n^{(\mathrm{tr})}(\x_n, \bu^{(m)}_n)
    \nonumber \\ &\qquad\quad
    + c_n^{(\mathrm{ca})}(\x_n) + c_n^{(\mathrm{co})}(\x_n),
    \label{eq:stage_cost}
\end{align}
with terminal cost $c_N(\x_N) = c_N(\x_N, \bm{0})$,
which we now explain in detail.
\subsubsection{Tracking Cost}
The tracking cost penalizes deviations from reference values:
\begin{align}
    c_n^{(\mathrm{tr})}\!\left(\x_n, \bu^{(m)}_n\right)
    &= \sum_{k=1}^{K} c_{k,n}^{(\mathrm{tr})}\!\left(\x_{k,n},\, \bu^{(m)}_{k,n}\right),
    \label{eq:tracking_cost} \\
    c_{k,n}^{(\mathrm{tr})}\!\left(\x_{k,n},\, \bu^{(m)}_{k,n}\right)
    &= \tilde{\x}_{k,n}^{(m)\top} \bm{Q}_{k,n}\, \tilde{\x}_{k,n}^{(m)}
     \nonumber \\ &\quad
     + \tilde{\bu}_{k,n}^{(m)\top} \bm{R}_{k,n}\, \tilde{\bu}_{k,n}^{(m)},
    \label{eq:tracking_cost_k}
\end{align}
where $\tilde{\x}_{k,n}^{(m)} \triangleq \x^{(m)}_{k,n} - \x^{(m,\mathrm{ref})}_{k,n}$
and $\tilde{\bu}_{k,n}^{(m)} \triangleq \bu^{(m)}_{k,n} - \bu^{(m,\mathrm{ref})}_{k,n}$
denote tracking errors from the reference trajectories $\x^{(m,\mathrm{ref})}_{k,n}$
and controls $\bu^{(m,\mathrm{ref})}_{k,n}$, while
$\bm{Q}_{k,n} \in \psdcone{N_{x_k}}$ and
$\bm{R}_{k,n} \in \pdcone{N_{u_k}}$.

\subsubsection{Collision Avoidance Cost}
The collision avoidance cost penalizes configurations where inter-agent
distance falls below $d_{\min} > 0$:
\begin{equation}
    c_n^{(\mathrm{ca})}\!\left(\x_n\right) =
    \sum_{k=1}^{K}
    \sum_{\substack{k'=1 \\ k' \neq k}}^{K}
    c_{k,k'}^{(\mathrm{ca})}\!\left(\x^{(m)}_{k,n},\, \x^{(m)}_{k',n}\right),
    \label{eq:ca_cost}
\end{equation}
where the pairwise penalty is
\begin{align} \nonumber
    c_{k,k'}^{(\mathrm{ca})}\!\left(\x^{(m)}_{k,n},\, \x^{(m)}_{k',n}\right) =
    \alpha \cdot
    \mathbf{1}\!\left[\left\|\x^{(m)}_{k,n} - \x^{(m)}_{k',n}\right\| < d_{\min}\right] \\
    \cdot \left(d^2_{\min} - \left\|\x^{(m)}_{k,n} - \x^{(m)}_{k',n}\right\|^2\right),
    \label{eq:ca_cost_k}
\end{align}
with $\alpha > 0$ a scalar penalty weight.

\subsubsection{Communication Cost}
The communication cost penalizes the accumulation of unserved data
backlog:
\begin{equation}
    c_n^{(\mathrm{co})}\!\left(\x_n\right) =
    \frac{\mu}{K} \sum_{k=1}^{K} q_{k,n}^2,
    \label{eq:comm_cost}
\end{equation}
where $\mu > 0$ trades off communication performance against tracking
and collision avoidance. Since $q_{k,n}$ is part of
$\x_{k,n} = [(\x^{(m)}_{k,n})\tran,\, q_{k,n}]\tran$, the
communication cost can be absorbed into the tracking cost by augmenting
$\bm{Q}_{k,n}$ with $\mu/K$ in the queue dimension.

Problem \eqref{eq:problem_full} is a centralized, non-linear, non-convex
program with both discrete and continuous variables,
which is intractable in general. We propose an
alternating optimization algorithm that decouples it into two structured
subproblems: an \textit{information subproblem}, obtained by fixing
$\{\bu^{(m)}_n\}_{n=0}^{N-1}$ and optimizing over
$\{\bu^{(w)}_n\}_{n=0}^{N-1}$,
\begin{align}
    \min_{\{\pi_n,\, \bm{S}_n\}_{n=0}^{N-1}} \quad
     \frac{\mu}{K}\sum_{n=0}^{N}\sum_{k=1}^{K} q_{k,n}^2
    \tag{P-I} \label{eq:problem_info} \quad 
    \text{s.t.} \quad \eqref{eq:queue},\; \eqref{eq:wireless_constraint}
\end{align}
and a \textit{motion subproblem}, obtained by fixing
$\{\bu^{(w)}_n\}_{n=0}^{N-1}$ and optimizing over
$\{\bu^{(m)}_n\}_{n=0}^{N-1}$,
\begin{align}
    \min_{\{\bu^{(m)}_n\}_{n=0}^{N-1}} \quad
    & c_N(\x_N) + \sum_{n=0}^{N-1} c_n\!\left(\x_n,\, \bu^{(m)}_n\right)
    \tag{P-M} \label{eq:problem_motion} \\
    \mathrm{s.t.} \quad
    & \x_{n+1} = \bm{f}\!\left(\x_n,\, \bu^{(m)}_n,\, \bu^{(w)}_n\right).
\end{align}
As we will show in the following, for fixed trajectories \cref{eq:problem_info} admits
a stability-optimal relaxation, while for fixed transmit policies a pure
Nash equilibrium of Eq.~\eqref{eq:problem_motion} is obtained efficiently via potential
iLQR \cite{kavuncu_potential_2021}.
\section{Main Results}
\label{sec:main_results}

\subsection{BC-MAC Duality and Stability-Optimal Policy}
\label{sec:stab_opt_policy}

As stated before, \eqref{eq:problem_info} is a stochastic, non-convex program
whose joint optimization over $\pi_n \in \Pi_K$ and $\bm{S}_n$ is
combinatorially hard. Instead, we minimize at each slot $n$ the
conditional drift of the Lyapunov function
$L(\bm{q}_n) \triangleq \|\bm{q}_n\|^2$,
yielding the slotwise weighted sum-rate maximization
\begin{align}
    \max_{\{\pi_n,\, \bm{S}_n\}_{n=0}^{N-1}} \quad
    \sum_{k=1}^{K} q_{k,n}\, R_{k,n}(\pi_n, \bm{S}_n)
    \tag{P-I$'$} \label{eq:problem_info_slotwise} \quad \mathrm{s.t.} \quad
    \eqref{eq:wireless_constraint}.
\end{align}
We will now show, that \eqref{eq:problem_info_slotwise} can be seen as a
stability-optimal relaxation of \eqref{eq:problem_info} in the spirit of
\cite{boche_optimal_2004,georgiadis2006resource}. 
Since $R_{k,n}$ in \eqref{eq:rate} is neither convex nor concave in
$\{\bm{S}_{k,n}\}_{k=1}^{K}$, \eqref{eq:problem_info_slotwise} is non-convex in
the MIMO-BC. We resolve this via BC-MAC duality
\cite{vishwanath_duality_2003}. The \emph{dual MIMO-MAC} shares the
channel matrices, noise variance, and power budget, but reverses the
signal flow: each AGV $k$ transmits
$\tilde{\bm{s}}_{k,n} \sim \gauss{\bm{\Sigma}_{k,n}} \in \C^{r_k}$
and the BS receives
\begin{equation}
    \bm{y}_n = \sum_{k=1}^{K} \ch_{k,n}\herm \tilde{\bm{s}}_{k,n} + \z_n,
    \quad \z_n \sim \gauss{\sigma^2 \eye_{\nt}},
    \label{eq:mac_rx}
\end{equation}
with $\bm{\Sigma}_{k,n} \in \psdcone{r_k}$,
$\sum_k \tr{\bm{\Sigma}_{k,n}} \leq P_{\max}$. Under
successive interference cancellation~(SIC) with decoding order
$\rho_n$, the achievable rate for user $\rho_n(k)$ is
\begin{align}
    &R^{\text{(SIC)}}_{k,n} = \log\det(\eye_{\nt} +
      \bm{Z}^{-1}_{\rho_n(k),n}
      \ch_{\rho_n(k),n}
      \bm{\Sigma}_{\rho_n(k),n}
      \ch\herm_{\rho_n(k),n}), \nonumber \\
    &\bm{Z}_{\rho_n(k),n} = \sigma^2\eye_{\nt} +
      \textstyle\sum_{k'<k} \ch_{\rho_n(k'),n}
      \bm{\Sigma}_{\rho_n(k'),n} \ch\herm_{\rho_n(k'),n}.
    \label{eq:rate_mac}
\end{align}

\begin{proposition}\label{thm:duality}
The capacity region of the MIMO-BC equals that of its dual MIMO-MAC
under the same sum power constraint:
$\mathcal{C}_{\text{BC}} = \mathcal{C}_{\text{dMAC}}$. For any BC
policy $\{\pi(k), \bm{S}_{k}\}_{k=1}^{K}$ achieving a rate tuple, there
exists a dual MAC policy $\{\rho(k), \bm{\Sigma}_{k}\}_{k=1}^{K}$ with
$\rho(k) = \pi(K\!+\!1\!-\!k)$ achieving the same rates, and vice
versa. The MAC-to-BC covariance transformation is
\begin{align}
    &\bm{X}_l = \bm{L}_l \bm{L}_{l}\herm, \quad
     \bm{Y}_l = \bm{F}_{l}\herm\bm{F}_{l}, \label{eq:trafo_chol} \\
    &\bm{F}_{l}^{-\mathrm{H}} \ch_l \bm{L}_l
     = \bm{U}_l \bm{\Lambda}_l \bm{V}_{l}\herm, \label{eq:trafo_svd} \\
    &\bm{Z}_l = \bm{V}_{l}\bm{U}_{l}\herm \bm{F}_l \bm{\Sigma}_l
      \bm{F}_{l}\herm
      \bm{U}_l \bm{\Lambda}_l \bm{V}_{l}\herm, \label{eq:trafo_Z} \\
    &\bm{S}_l = \bm{L}_l^{-1}\bm{Z}_l \bm{L}_l, \label{eq:trafo_last}
\end{align}
for $l \in \{\rho(K),\dots,\rho(1)\}$, where
$\bm{X}_l \triangleq \bm{Y}_{\pi(l)}$ and
$\bm{Y}_l \triangleq \bm{Z}_{\rho(l)}$ are the BC and MAC
interference-plus-noise matrices from \eqref{eq:rate} and
\eqref{eq:rate_mac}, $\bm{L}_l$ and $\bm{F}_l$ are their
Cholesky factors, and $\bm{U}_l \bm{\Lambda}_l \bm{V}_l\herm$ is
the reduced SVD \cite{hunger_general_2008}.
\end{proposition}

Proposition~\ref{thm:duality}, first proven in 
\cite{vishwanath_duality_2003},
converts \eqref{eq:problem_info_slotwise}
into a convex program in the dual MAC, which is also where the ordering
is determined. For the MIMO-MAC, the throughput-optimal slotwise policy
decodes in \emph{decreasing} order of queue length,
$\rho_n^\star : q_{\rho_n^\star(1),n} \geq \dots \geq
q_{\rho_n^\star(K),n}$, with covariances $\bm{\Sigma}_n^\star$ maximizing the queue-weighted
sum rate $\sum_k q_{\rho_n^\star(k),n}
R^{\text{(SIC)}}_{\rho_n^\star(k),n}$ subject to
$\sum_k \tr{\bm{\Sigma}_{k,n}} \leq P_{\max}$
\cite{boche_optimal_2004}. The order costs a single $O(K\log K)$ sort
\cite{boche_optimization-theoretic_2007}, and the covariance step is a
convex SDP for fixed $\rho_n^\star$
\cite{boche_optimization-theoretic_2007, hunger_general_2008}. The BC
encoding order follows by reversal,
$\pi_n^\star(k) = \rho_n^\star(K\!+\!1\!-\!k)$, and the BC
covariances via \eqref{eq:trafo_chol}--\eqref{eq:trafo_last}. The
ordering is therefore never assumed optimal in the BC. It is optimal in
the MAC, which is what \cite{boche_optimization-theoretic_2007}
establishes, and Proposition~\ref{thm:duality} carries it to the BC at
equal total power and equal rates.

This settles optimality in the MAC, but not yet in the BC. Stability is
a property of the queueing process rather than of the rate region, so
equal capacity regions alone do not imply that the two systems
stabilize the same arrival rates. Proving the two stability regions
equal closes that gap and identifies the operating point reached by the
dual MAC policy as an information-theoretic limit rather than an
artifact of the slotwise construction. 
Before stating the main results, we need additional definitions.

The \emph{stability region} $\mathcal{D}$ of a queueing system is the
closure of all arrival rate vectors $\bm{\lambda} \geq \bm{0}$ for
which there exists a transmit policy rendering the queues weakly stable,
i.e., $\limsup_{n\to\infty} \Pr[\|\bm{q}_n\| > B] < \epsilon$ for all
$\epsilon > 0$ and some $B > 0$
\cite{boche_optimal_2004}. The \emph{ergodic capacity region}
$\mathcal{C}_{\text{eMAC}}$ is the MAC capacity region with the
$\log\det$ terms replaced by expectations over the stationary channel
distribution.

\begin{proposition}
\label{prop:stab_region_equality}
Let $\mathcal{D}_{\text{BC}}$ and $\mathcal{D}_{\text{MAC}}$ denote the
stability regions of the MIMO-BC and dual MIMO-MAC queueing
systems~\eqref{eq:queue}, respectively, under the per-slot power
constraint in \eqref{eq:wireless_constraint}. Then
$\mathcal{D}_{\text{BC}} = \mathcal{D}_{\text{MAC}} =
\mathcal{C}_{\text{eMAC}}$.
\end{proposition}
\begin{proof}[Proof (Sketch)]
$\mathcal{D}_{\text{MAC}} = \mathcal{C}_{\text{eMAC}}$ follows
from \cite[Thm.~1]{boche_optimal_2004}. For either inclusion, fix a
policy stabilizing one system. Under the per-slot power constraint,
Proposition~\ref{thm:duality} supplies at every slot a policy for the
other system at equal total power and equal rates, so the two share the
same queue update \eqref{eq:queue}, the same arrivals, and hence the
same Lyapunov drift
$\Delta L_n = \expec{\|\bm{q}_{n+1}\|^2 - \|\bm{q}_{n}\|^2 \mid
\bm{q}_{n}}$ at every slot. The Foster condition therefore transfers
with identical constants, and were no MAC policy to achieve a negative
drift, per-slot duality would prevent any BC policy from doing so.
\end{proof}

The per-slot power constraint is what separates
Proposition~\ref{prop:stab_region_equality} from a restatement of
duality. Under it, Proposition~\ref{thm:duality} applies independently
at each slot, giving a pointwise rate equivalence that transfers the
drift constants directly. Under a long-term average power constraint the
equivalence fails, because the duality transformation must then be
applied jointly across time by water-filling over fading states.
Establishing the same equality there requires the ergodic duality
machinery of \cite{jindal2004duality} together
with arguments relating long-term power allocation to queueing stability
\cite{georgiadis2006resource}.

Proposition~\ref{prop:stab_region_equality} has three consequences.
First, whenever the arrival rates satisfy
$\bm{\lambda} \in \mathrm{int}(\mathcal{D}_{\text{BC}})$, the slotwise
policy solving \eqref{eq:problem_info_slotwise} via the dual MAC renders
the queues weakly stable \cite{boche_optimal_2004}. Second, the
stability region coincides with the ergodic capacity region, meaning the
system operates at its fundamental information-theoretic limit. Third,
the slotwise design is throughput-optimal.
To better see this, square
\eqref{eq:queue} and take conditional expectations bounds the one-step
drift by
$\Delta L_n \leq B - 2\Delta T \sum_{k} q_{k,n}
(\expec{R_{k,n} \mid \bm{q}_{n}} - \lambda_k/\Delta T)$,
where $B$ depends only on $P_{\max}$, $\Delta T$, and the first two
moments of the arrivals. The only term in this bound that
the slot-$n$ decision affects is the queue-weighted sum rate, so
minimizing the drift bound is exactly maximizing
$\sum_k q_{k,n}R_{k,n}$, which is what the decreasing-queue-length
order and the dual MAC covariances attain. If moreover
$\bm{\lambda} + \epsilon\bm{1} \in \mathcal{D}_{\text{BC}}$ for some
slack $\epsilon > 0$, the queues are strongly stable with time-average
expected backlog bounded by $B/(2\epsilon)$. Optimizing a horizon-aware
queue cost is therefore not needed for throughput optimality.

\subsection{Potential Game Structure of the Motion Subproblem}
\label{sec:pdgs}

For fixed $\{\bu^{(w)}_n\}_{n=0}^{N-1}$, the motion subproblem
\eqref{eq:problem_motion} induces a differential game $\Gamma^N_{\x_0}$
among $K$ agents over the horizon $N$ from the initial state $\x_0$.
Each agent $k$ minimizes
$J_k(\x_n, \bu^{(m)}_n) = S_k(\x_{k,N}) + \sum_{n=0}^{N-1} L_k(\x_n, \bu^{(m)}_n)$,
where the running cost decomposes into tracking, collision avoidance, and
communication components as in
\eqref{eq:tracking_cost_k}--\eqref{eq:comm_cost}.
A game is a \emph{potential differential game}
\cite{fonseca-morales_potential_2018} if there exists a single optimal
control problem whose solutions are open-loop Nash equilibria.

\begin{proposition}[Potential Game Structure
{\cite{kavuncu_potential_2021}}]
\label{thm:pdg_motion}
Under the cost structure
\eqref{eq:tracking_cost_k}--\eqref{eq:comm_cost} and fixed
$\{\bu^{(w)}_n\}_{n=0}^{N-1}$, if the collision avoidance costs satisfy
$c_{k,k'}^{(\mathrm{ca})}(\x^{(m)}_{k,n}, \x^{(m)}_{k',n}) =
c_{k',k}^{(\mathrm{ca})}(\x^{(m)}_{k',n}, \x^{(m)}_{k,n})$ for all
$k \neq k'$,
\label{eq:symmetry}
then $\Gamma^N_{\x_0}$ is a potential differential game with potentials
\begin{align}
    p(\x_n, \bu^{(m)}_n)
        &= c_n^{(\mathrm{tr})}\!\left(\x_n, \bu^{(m)}_n\right)
         + \sum_{k < k'}
           c_{k,k'}^{(\mathrm{ca})}\!\left(\x^{(m)}_{k,n},
           \x^{(m)}_{k',n}\right)
        \nonumber \\
        &+ c_n^{(\mathrm{co})}\!\left(\x_n\right),
    \label{eq:potential_running} \\
    \bar{s}(\x_N)
        &= c_N^{(\mathrm{tr})}\!\left(\x_N, \bm{0}\right)
         + c_N^{(\mathrm{co})}\!\left(\x_N\right).
    \label{eq:potential_terminal}
\end{align}
Consequently, \eqref{eq:problem_motion} always possesses a pure
open-loop Nash equilibrium, obtainable by solving
\begin{align}
    \min_{\{\bu^{(m)}_n\}_{n=0}^{N-1}} \quad
    & \bar{s}(\x_N) + \sum_{n=0}^{N-1} p(\x_n, \bu^{(m)}_n)
    \tag{OCP} \label{eq:ocp} \\
    \mathrm{s.t.} \quad
    & \x_{n+1} = \bm{f}\!\left(\x_n,\, \bu^{(m)}_n,\, \bu^{(w)}_n\right).
\end{align}
\end{proposition}
\begin{proof}[Proof (Sketch)]
For each agent $k$, define $c_k$ and $s_k$ depending only on agents
other than $k$. Under the symmetry condition, one verifies
$L_k = p + c_k$ and $S_k = \bar{s} + s_k$, satisfying
\cite[Theorem~1]{kavuncu_potential_2021}.
\end{proof}

The pure Nash equilibrium yields deterministic trajectories, hence a
trivially ergodic channel sequence $\{\ch_{k,n}\}_{k=1,\,n=0}^{K,\,N-1}$,
which is what
Proposition~\ref{prop:stab_region_equality} requires.

\subsection{Potential iLQR}
\label{sec:ilqr}

For notational simplicity we write $\bu_n \triangleq \bu^{(m)}_n$
throughout this subsection.
We solve \eqref{eq:ocp} via iterative Linear Quadratic
Regulation~(iLQR)~\cite{li_iterative_2007}. Given a nominal trajectory
$(\overline{\bm{X}}, \overline{\bm{U}})$ and the deviations
$\xdel_n \triangleq \x_n - \xbar_n$ and
$\udel_n \triangleq \bu_n - \ubar_n$, iLQR linearizes the dynamics and
quadraticizes the potential around $(\xbar_n, \ubar_n)$: 
\begin{align}
    &\xdel_{n+1} = \fx\,\xdel_n + \fu\,\udel_n,
    \label{eq:lin_dyn} \\
    &\delta p_n =
     \begin{bmatrix}\xdel_n \\ \udel_n\end{bmatrix}^{\!\top}
     \!\begin{bmatrix}\cx \\ \cu\end{bmatrix}
    + \frac{1}{2}
     \begin{bmatrix}\xdel_n \\ \udel_n\end{bmatrix}^{\!\top}
     \!\begin{bmatrix}\cxx & \cxu \\ \cux & \cuu\end{bmatrix}
     \begin{bmatrix}\xdel_n \\ \udel_n\end{bmatrix},
    \label{eq:quad_cost}
\end{align}
where $\delta p_n \triangleq p(\x_n, \bu_n) - p(\xbar_n, \ubar_n)$,
$\fx$, $\fu$ are the Jacobians of $\bm{f}$ in
Eq.~\eqref{eq:state_space_full} and $\cx$, $\cu$, $\cxx$, $\cuu$,
$\cux$ are the derivatives of $p$ in Eq.~\eqref{eq:potential_running},
all evaluated at the nominal point, and $\bm{c}_N$, $\bm{C}_{\x\x_N}$
are the gradient and Hessian of $\bar{s}$ in
Eq.~\eqref{eq:potential_terminal} at $\xbar_N$.
The backward Riccati recursion starting from
$\sxx_N = \bm{C}_{\x\x_N}$,
$\sx_N = \bm{c}_N$ propagates the value function
$V_n(\xdel_n) = s_n + \xdel_n\tran\sx_n +
\frac{1}{2}\xdel_n\tran\sxx_n\,\xdel_n$
and yields the optimal affine control deviation as in \cite{andrei2025joint}
\begin{align}
    \udel_n^\star &= \lff + \lfb\,\xdel_n,
    \label{eq:affine_ctrl} \\
    \lff &= -(\bm{R}_n + \alpha\eye)^{-1}(\cu + \fu\tran\sx_{n+1}),
    \label{eq:ff_gain} \\
    \lfb &= -(\bm{R}_n + \alpha\eye)^{-1}(\cux + \fu\tran\sxx_{n+1}\,\fx),
    \label{eq:fb_gain}
\end{align}
where
$\bm{R}_n = \cuu + \fu\tran\sxx_{n+1}\,\fu$ and
$\alpha > 0$ ensuring positive definiteness of $\bm{R}_n + \alpha\eye$. 
The trajectory is updated via a
line-searched forward pass:
$\ubar_n \leftarrow \ubar_n + \beta\lff + \lfb(\xbar_n - \xbar_n^{\mathrm{prev}})$,
with step $\beta \in (0,1]$ chosen to ensure cost decrease. Applied to
\eqref{eq:ocp}, this yields potential
iLQR~\cite{kavuncu_potential_2021}, whose minimizer is a pure Nash
equilibrium by Proposition~\ref{thm:pdg_motion}.

\subsection{Alternating Optimization}
\label{sec:altopt}

Algorithm~\ref{alg:altopt} alternates between the information and motion
updates. The information update solves \eqref{eq:problem_info_slotwise}
independently at each slot via the dual MAC, treating the current
channels as fixed. The motion update solves \eqref{eq:ocp} via potential
iLQR, treating the transmit policy as fixed.

\begin{algorithm}[t]
\caption{Alternating Optimization for~\eqref{eq:problem_full}}
\label{alg:altopt}
\begin{algorithmic}[1]
\Require Initial state $\x_0$, initial motion controls
    $\overline{\bm{U}}^{(m),(0)}$, threshold
    $\epsilon_{\mathrm{alt}}$, max.\ iterations $I_{\max}$
\Ensure Motion controls $\bu^{(m)\star}$, transmit policy
    $\{\bu^{(w)\star}_n\}_{n=0}^{N-1}$
\State Roll out $\overline{\bm{U}}^{(m),(0)}$ to get
    $\overline{\bm{X}}^{(0)}$, channels $\{\ch_{k,n}^{(0)}\}_{k=1,\,n=0}^{K,\,N-1}$
\State $i \leftarrow 0$
\Repeat
    \State \textbf{Information update:}
    \For{$n = 0, \dots, N-1$}
        \State Solve \eqref{eq:problem_info_slotwise} via dual MAC;
            recover BC covariances via
            \eqref{eq:trafo_chol}--\eqref{eq:trafo_last}
    \EndFor
    \State Simulate queues under new policy
    \State \textbf{Motion update:}
    \State Solve \eqref{eq:ocp} via potential iLQR
    \State Roll out; update channels; evaluate $J^{(i+1)}$;
        $i \leftarrow i + 1$
\Until{$|J^{(i+1)} - J^{(i)}|/|J^{(i)}| < \epsilon_{\mathrm{alt}}$
    \textbf{or} $i + 1 > I_{\max}$}
\end{algorithmic}
\end{algorithm}

\begin{proposition}[Convergence of Algorithm~\ref{alg:altopt}]
\label{thm:altopt_conv}
Assume the motion control sets $\mathcal{U}^{(m)}_k$ are compact, the
dynamics $\bm{f}_k^{(m)}$ and channel map $\ch_k(\cdot)$ are continuous,
and the inner iLQR loop converges at each outer iteration. Then the
sequence $\{(\bu^{(m),(i)}, \bu^{(w),(i)})\}_{i \geq 0}$ admits a
convergent subsequence, and every limit point
$(\bu^{(m),\star}, \bu^{(w),\star})$ satisfies:
\begin{itemize}
    \item $\bu^{(w),\star}_n$ is the stability-optimal transmit
    policy for the channels induced by $\bu^{(m),\star}$;
    \item $\bu^{(m),\star}$ is a local Nash equilibrium of
    $\Gamma^N_{\x_0}$ under $\bu^{(w),\star}$.
\end{itemize}
\end{proposition}
\begin{proof}[Proof (Sketch)]
Compactness gives convergent subsequences. 
The dual MAC solution depends
continuously on the channels, so the wireless policy at any limit point
is stability-optimal. The iLQR stationarity conditions are continuous, so
the motion controls are stationary for \eqref{eq:ocp}, which by
Proposition~\ref{thm:pdg_motion} is a local Nash equilibrium.
\end{proof}

\begin{remark}[Per-Iteration Queue Stability]
\label{rmk:periter_stab}
Queue stability holds at \emph{every} outer iteration of
Algorithm~\ref{alg:altopt}, not only at convergence. By
Proposition~\ref{thm:pdg_motion}, the motion update always yields
deterministic controls and hence a deterministic, trivially ergodic
channel sequence, precisely the condition under which
Proposition~\ref{prop:stab_region_equality} guarantees weak stability.
This holds independently of $\mu > 0$.
\end{remark}

\section{Numerical Results}
\label{sec:results}
\subsection{Setup}

We consider $K = 4$ agents with four-dimensional unicycle dynamics. Each
agent $k$ has motion state
$\x^{(m)}_{k,n} = [x_k, y_k, \theta_k, v_k]^\top \in \R^4$ and controls
$\bu^{(m)}_{k,n} = [a_k, \omega_k]^\top \in \R^2$ (acceleration and
angular rate), evolving as
\begin{align}
    &\x^{(m)}_{k,n+1} = \x^{(m)}_{k,n}
    \nonumber \\ &\quad
    + \Delta t \left[ v_{k,n} \cos\theta_{k,n},\, v_{k,n} \sin\theta_{k,n},\,
    \omega_{k,n},\, a_{k,n} \right]^\top\!,
    \label{eq:unicycle_sim}
\end{align}
with time step $\Delta t = 0.05$\,s and horizon $N = 100$ slots. The BS
is located at $\bm{p}_{\mathrm{BS}} = (2.0, 6.0)$\,m with $\nt = 8$
transmit antennas, and each agent has $r_k = 2$ receive antennas. The
channel follows a line-of-sight model
\begin{align}
    &\ch_{k,n} = d_k^{-\tfrac{\alpha}{2}}(\x^{(m)}_{k,n})\,
    \bm{a}_r(\varphi_{k,n} (\x^{(m)}_{k,n}))
    \nonumber \\ &\qquad\qquad\quad
    \cdot\, \bm{a}_t\herm(\vartheta_{k,n}(\x^{(m)}_{k,n})) \odot \bm{G}_{k},
    \label{eq:channel_sim}
\end{align}
where $d_k(\cdot)$ is the BS-to-agent distance,
$\bm{a}_r(\varphi_{k,n}) \in \C^{r_k}$ and
$\bm{a}_t(\vartheta_{k,n}) \in \C^{\nt}$ are the receive and transmit
steering vectors, parameterized by the direction of arrival
$\varphi_{k,n}$ and the direction of departure $\vartheta_{k,n}$ that the
agent-BS geometry determines, $\bm{G}_{k} \in \C^{r_k \times \nt}$ is a
random matrix drawn once at initialization with i.i.d.\
$\mathcal{CN}(0,1)$ entries, and $\odot$ denotes the Hadamard product.
The path-loss exponent is $\alpha = 2.0$, the noise variance
$\sigma^2 = 0.1$, the power budget $P_{\max} = 10^4$, and arrivals are
$b_{k,n} \sim \mathrm{Poiss}(\lambda \Delta t)$ with
$\lambda = 5$\,bit/slot. The tracking cost uses
$\bm{Q}_{k,n} = \eye_{N_{x_k}}$ (terminal weight $10^3$),
$\bm{R}_{k,n} = \eye_{N_{u_k}}$, and collision threshold
$d_{\min} = 0.25$\,m. The coupling weight $\mu$ is swept over
$\{10^{-6}, 10^{-3}, 0.1, 0.5, 1.0, 10.0\}$.

To isolate the effect of the transmit policy, we compare against ten
benchmarks spanning two precoders, zero-forcing~(ZF) with queue-weighted
water-filling \cite{peel2005vector, tse2005fundamentals} and SVD-based
eigenbeamforming \cite{tse2005fundamentals}, and five schedulers, namely
constant, round-robin, max-rate
\cite{tse2005fundamentals, viswanath2002opportunistic}, proportional
fair \cite{viswanath2002opportunistic}, and DPC encoding order. All
share the same alternating framework and iLQR solver, so only the
transmit policy differs. The initial trajectories are chosen such that
agents navigate toward the BS, so that channel quality improves along
the trajectory.

\subsection{Convergence}
\label{sec:rq1}

\begin{figure}[t]
    \centering
    \definecolor{mu0}{HTML}{440154}
\definecolor{mu1}{HTML}{3A528B}
\definecolor{mu2}{HTML}{20908C}
\definecolor{mu3}{HTML}{5EC961}
\definecolor{mu4}{HTML}{FDE724}
\begin{tikzpicture}
\begin{axis}[
  width=0.75\columnwidth,
  height=0.28\columnwidth,
  scale only axis,
  xlabel={Alt.-opt.\ iteration},
  ylabel={$(J_i - J_{\min}) / (J_{\max} - J_{\min})$},
  xmin=1, xmax=76,
  ymin=-0.05, ymax=1.05,
  grid=major,
  grid style={dashed, gray!40, line width=0.3pt},
  tick label style={font=\footnotesize},
  label style={font=\footnotesize},
  legend pos=north east,
  legend style={
    font=\footnotesize,
    draw=gray!60, fill=white, fill opacity=0.9, text opacity=1,
  },
]
\addplot[mu0, thick, mark=none] coordinates { (1,0) };
\addlegendentry{$\mu=10^{-6}$}
\addplot[only marks, mark=*, mark size=1.3pt, mu0, forget plot]
  coordinates { (1,0) };
\addplot[mu1, thick, mark=none] coordinates { (1,0.392719) (2,0.294539) (3,0.267694) (4,0.0846177) (5,0.0934607) };
\addlegendentry{$\mu=10^{-3}$}
\addplot[only marks, mark=*, mark size=1.3pt, mu1, forget plot]
  coordinates { (5,0.0934607) };
\addplot[mu2, thick, mark=none] coordinates { (1,0.427237) (2,0.367189) (3,0.309225) (4,0.141496) (5,0.155856) (6,0.119591) 
       (7,0.0908031) (8,0.100939) (9,0.111646) (10,0.131954) (11,0.151157) (12,0.162448) 
       (13,0.172476) (14,0.13529) (15,0.119647) (16,0.100407) (17,0.114157) (18,0.116505) 
       (19,0.135464) (20,0.119584) (21,0.133781) (22,0.133299) (23,0.140421) (24,0.147671) 
       (25,0.166734) (26,0.16161) (27,0.163419) (28,0.161099) (29,0.156081) (30,0.137007) 
       (31,0.136394) (32,0.114705) (33,0.141643) (34,0.115958) (35,0.143553) (36,0.149911) 
       (37,0.143715) (38,0.129832) (39,0.156425) (40,0.130752) (41,0.115202) (42,0.119025) 
       (43,0.0865618) (44,0.073622) (45,0.0834351) (46,0.0874381) (47,0.11664) (48,0.144925) 
       (49,0.162229) (50,0.147309) (51,0.135805) (52,0.0956745) (53,0.0820869) (54,0.0931086) 
       (55,0.104418) (56,0.115592) (57,0.158006) (58,0.126009) (59,0.115087) (60,0.121412) 
       (61,0.109488) (62,0.0873449) (63,0.106716) (64,0.11007) (65,0.103218) (66,0.109262) 
       (67,0.149683) (68,0.145341) (69,0.117936) (70,0.134063) (71,0.162768) (72,0.14408) 
       (73,0.15498) (74,0.16345) (75,0.162492) (76,0.15131) };
\addlegendentry{$\mu=10^{-1}$}
\addplot[only marks, mark=*, mark size=1.3pt, mu2, forget plot]
  coordinates { (76,0.15131) };
\addplot[mu3, thick, mark=none] coordinates { (1,0.753185) (2,0.611773) (3,0.524481) (4,0.358369) (5,0.232369) (6,0.176089) 
       (7,0.138582) (8,0.127514) (9,0.102147) (10,0.088237) (11,0.0649744) (12,0.0866325) 
       };
\addlegendentry{$\mu=10^{0}$}
\addplot[only marks, mark=*, mark size=1.3pt, mu3, forget plot]
  coordinates { (12,0.0866325) };
\addplot[mu4, thick, mark=none] coordinates { (1,0.166229) (2,0.129656) (3,0.107248) (4,0.0499015) (5,0.0501141) (6,0.0163263) 
       (7,0.0134074) (8,0.0116184) (9,0.0106994) (10,0.00954564) (11,0.0158478) (12,0.0164417) 
       (13,0.0161207) (14,0.028896) (15,0.0307443) (16,0.0233409) (17,0.024644) (18,0.0857208) 
       (19,0.0748226) (20,0.0852757) (21,0.0881941) (22,0.0863057) (23,0.0291042) (24,0.0266902) 
       (25,0.0146413) (26,0.0532558) (27,0.0559831) (28,0.055913) (29,0.0658576) (30,0.0626936) 
       (31,0.0202162) (32,0.216412) (33,0.211382) (34,0.235679) (35,0.235593) (36,0.26483) 
       (37,0.0810376) (38,0.107735) };
\addlegendentry{$\mu=10^{1}$}
\addplot[only marks, mark=*, mark size=1.3pt, mu4, forget plot]
  coordinates { (38,0.107735) };
\end{axis}
\end{tikzpicture}
    \caption{Normalized cost versus outer iteration of
    Algorithm~\ref{alg:altopt} for different values of $\mu$.
    Circular markers indicate first convergence
    ($|\Delta J| < 10^{-5}$), reached well inside the budget of
    $I_{\max} = 100$ outer iterations.}
    \label{fig:rq1_conv}
\end{figure}
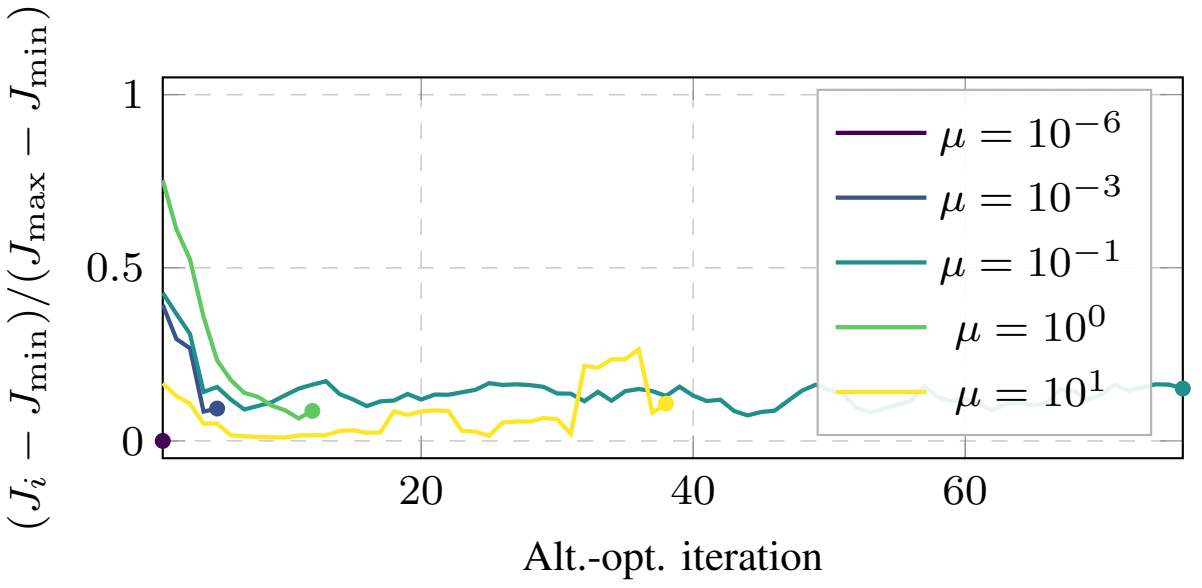

\begin{figure*}[!t]
    \centering
    \input{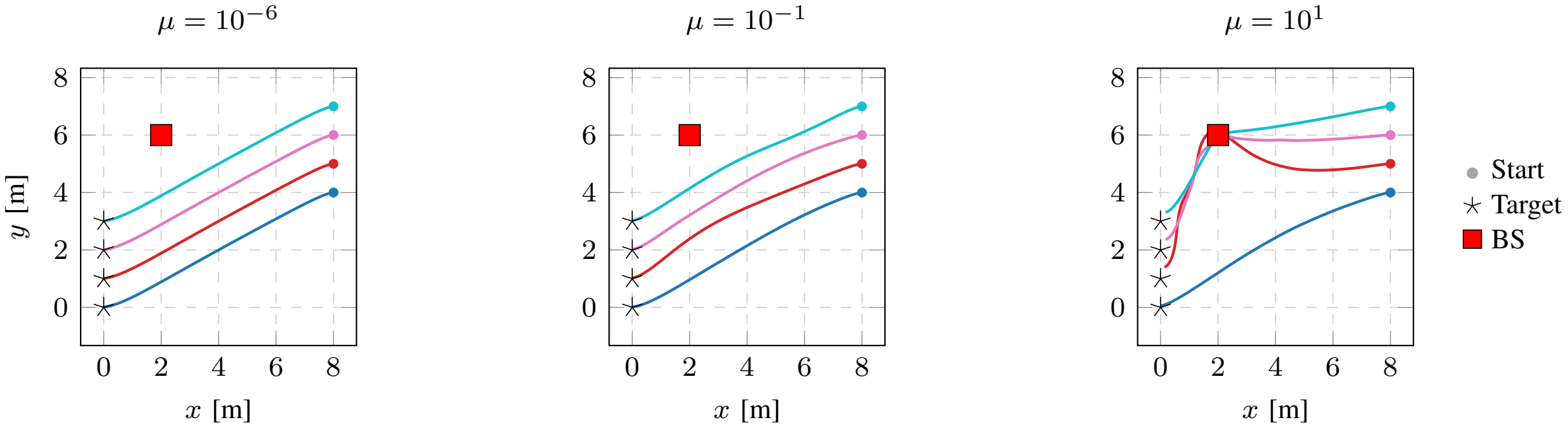}
    \caption{Converged trajectories for
    $\mu \in \{10^{-6}, 10^{-1}, 10^{1}\}$. Larger $\mu$ curves them
    toward the BS for better channel quality.}
    \label{fig:rq1_traj_closer}
\end{figure*}

Fig.~\ref{fig:rq1_conv} shows the normalized joint cost versus outer
iteration. For small $\mu$ ($= 10^{-6}$), the cost drops to its minimum
within two iterations, reflecting monotone iLQR descent in the decoupled
regime. For moderate $\mu$ ($= 10^{-1}$), the cost exhibits a noisy
downward trend as the information and motion updates alternately improve
their respective objectives, yet it still converges long before the
$I_{\max} = 100$ iteration budget is exhausted. For large $\mu$ ($= 10^1$), the initial
transient is more pronounced but the cost converges to a stable
neighborhood. Queue stability is maintained at every iteration, as
guaranteed by Remark~\ref{rmk:periter_stab}.

Fig.~\ref{fig:rq1_traj_closer} shows the converged trajectories for
three values of $\mu$. For small $\mu$, agents follow near-straight
paths to their targets. For moderate $\mu$, agents curve toward the BS
to improve channel quality. For large $\mu$, agents detour significantly
toward the BS before reaching their targets, trading path efficiency for
queue performance.

\subsection{Queue Stability}
\label{sec:rq2}

\begin{figure*}[!t]
    \centering
    \input{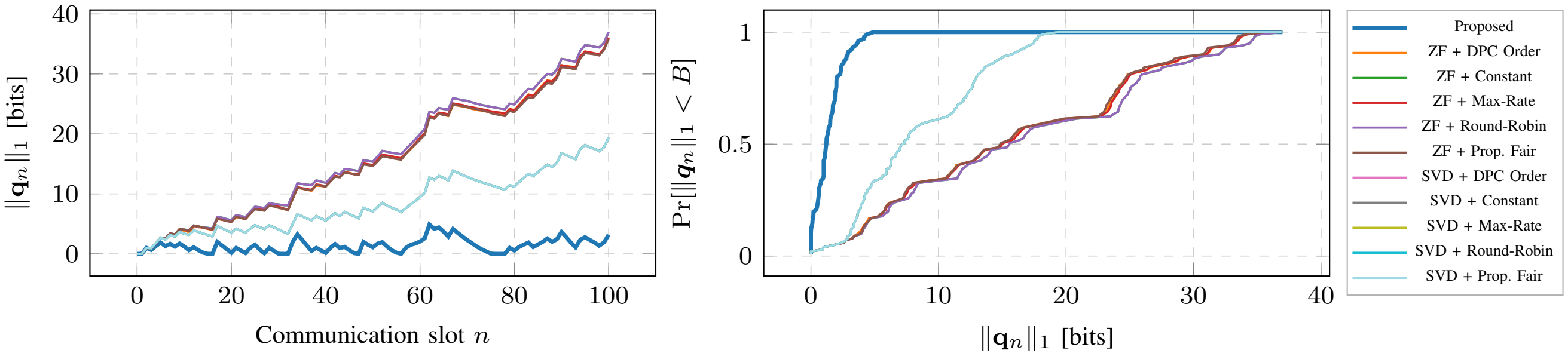}
    \caption{Queue stability for $\mu = 10^{-3}$.
    \textbf{Left:} the total backlog $\|\bm{q}_n\|_1$ over the horizon,
    which stays bounded under the proposed policy and grows under every
    benchmark. \textbf{Right:} its empirical CDF $\Pr[\|\bm{q}_n\|_1 < B]$, the
    quantity the weak stability definition bounds, which the proposed
    policy stochastically dominates.}
    \label{fig:rq2_queues}
\end{figure*}

Fig.~\ref{fig:rq2_queues} evaluates queue stability. The left panel shows
$\|\bm{q}_n\|_1 = \sum_k q_{k,n}$ versus slot $n$. Under the proposed
transmit policy, the backlog remains below $5$\,bits throughout the
horizon, confirming the stability guarantee of
Proposition~\ref{prop:stab_region_equality}. All ten benchmark policies
exhibit monotonically growing backlogs, reaching $25$--$38$\,bits by
slot $100$. The right panel shows the empirical CDF, where the proposed
method stochastically dominates all benchmarks, with
$\|\bm{q}_n\|_1 < 5$\,bits with probability exceeding $0.8$.

The $\mu$-sweep confirms that stability is structural rather than
$\mu$-dependent. It is delivered by the queue-weighted transmit policy,
which never sees $\mu$, so weighting the queue cost essentially to zero
does not destabilize the system, as Remark~\ref{rmk:periter_stab}
predicts.

\section{Conclusions}
\label{sec:conclusions}
This paper proposed a joint wireless system design and motion control
framework for MIMO broadcast networks with mobile agents. We proved that
a stability-optimal transmit policy exists for any ergodic channel
process and follows from convex optimization in the dual MAC, that the
motion subproblem is a potential differential game whose pure Nash
equilibrium is computable via potential iLQR, and that the alternating
procedure maintains queue stability at every iteration.

It already extends to larger and more realistic deployments, since
real-time multimodal digital twins
\cite{andrei2024digital} supply its state-dependent
channel parameters from measured data.

In future work, we will extend the framework to a mobile base station
via a hierarchical Stackelberg game formulation and develop analogous
analyses for the MIMO MAC and interference channel settings.

\printbibliography

\end{document}